\documentclass[12pt,a4paper]{article}
\usepackage[margin=1in]{geometry}
\usepackage{setspace}
\usepackage{amsmath,amssymb,amsthm}
\usepackage{graphicx}
\usepackage{xcolor}
\usepackage{array}
\usepackage{booktabs}
\usepackage[round,authoryear]{natbib}
\let\cite\citep
\usepackage{url}
\usepackage{hyperref}
\newtheorem{assumption}{Assumption}
\newtheorem{lemma}{Lemma}
\newtheorem{theorem}{Theorem}

\title{Scalar Representations of Generalized Propensity Scores: Preserving the Balancing Property}
\author{Stacia M. DeSantis$^{1}$, Md Faruk Hossain$^{2}$, Christoph Lange$^{3}$, and Vahed Maroufy$^{2}$\\[1ex]
\small $^{1}$Peter O'Donnell Jr. School of Public Health, University of Texas Southwestern Medical Center\\
\small $^{2}$School of Public Health, University of Texas Health Science Center at Houston\\
\small $^{3}$Harvard T.H. Chan School of Public Health and Harvard Medical School\\[1ex]
\small Corresponding author: Stacia M. DeSantis\\
\small 5323 Harry Hines Blvd., Dallas, TX 75390-9066\\
\small stacia.desantis@utsouthwestern.edu}
\date{}
\begin{document}
\maketitle
\begin{abstract}

We establish that the generalized propensity score cumulative
distribution function scalar $a(X)$ preserves the
balancing property for an ordinal exposure or treatment, $Z$,
where $X$ denotes observed covariates, such that $Z \perp X \mid a(X).$
Specifically, we show that $a(X)$ is a strictly monotone,
one-to-one transformation of the scalar balancing index
$\theta(X)$ from the ordinal propensity-function framework.
This result is established through geometric uniqueness and
order-preservation arguments for the nonlinear least-squares
projection underlying the GPS-CDF construction.
 Unlike existing scalar balancing scores, which are derived from parametric treatment-assignment models, the GPS-CDF scalar is constructed directly from the entire estimated generalized propensity score vector, without requiring a parametric scalar propensity-function representation. To our knowledge, this is the first such nonparametric scalar
balancing score. Our result closes a gap between an empirically motivated
construction, previously shown to perform well for matching and stratification,
and the theoretical balancing-score framework. In four observational datasets, the scalar was perfectly rank-correlated with the proportional-odds index, and stratification on it reduced the maximum standardized mean difference below 0.2 in each dataset, although residual imbalance depended on the dataset.
\end{abstract}
\bigskip
\section{Introduction}
\subsection{Balancing Scores for Multi-Valued Treatments}
Let \(Z \in \{1,\ldots,K\}\) denote an ordinal treatment (or exposure) with \(K\) ordered levels, and let \(X\) denote the vector of observed covariates. \citet{Rosenbaum} introduced  the propensity score as a balancing score for binary treatments. \citet{Imbens} extended this framework to multi-valued treatments through the generalized propensity score (GPS).

Let
\begin{equation}
\label{eq:gps}
r(X)=\bigl(r_1(X),\ldots,r_K(X)\bigr),
\qquad
r_k(X)=P(Z=k\mid X),
\end{equation}

denote the generalized propensity score (GPS). It is well established that the GPS is a balancing score,
\begin{equation}
\label{eq:bal_gps}
Z \perp X \mid r(X),
\end{equation}
for multi-valued treatments \cite{Imbens} and, more generally, for arbitrary treatment regimes \citep{Imai}. Specifically, \citet{Imai} further show that when the treatment assignment mechanism admits a low-dimensional representation,
\begin{equation}
\label{eq:single_index}
P(Z\mid X)=P(Z\mid \theta(X)),
\end{equation}
the parameter $\theta(X)$ is itself a balancing score:
\begin{equation}
\label{eq:bal_theta}
Z \perp X \mid \theta(X).
\end{equation}

Thus, balancing may be achieved either by conditioning on the full GPS vector or on a lower-dimensional representation that preserves the treatment assignment mechanism. In the ordinal treatment setting, a common example is the proportional-odds model, where the treatment assignment mechanism is characterized by the scalar linear predictor \(\theta(X)=X^\top\beta\). This framework underlies existing ordinal propensity score approaches based on proportional-odds models \cite{Lu}.

\subsection{The Generalized Propensity Score Cumulative Distribution Function Construction (GPS-CDF)}

The GPS-CDF construction was first introduced by \citet{Brown} for multi-valued treatments and later extended to ordinal treatments by \citet{Greene}. In the ordinal setting, the method constructs a scalar representation that utilizes the entire GPS vector. Beginning with the ordinal GPS vector and constructing its cumulative representation,

\begin{equation}
\label{eq:cdf}
F(X)
=
\left(
r_1(X),
r_1(X)+r_2(X),
\ldots,
\sum_{j=1}^{K-1}r_j(X),
1
\right),
\end{equation}

which summarizes the entire treatment assignment distribution for a subject. The cumulative representation is then approximated by the one-parameter power family

\begin{equation}
\label{eq:power}
F_k(X)
\approx
d_k^{\exp(a(X))},
\qquad
k=1,\ldots,K,
\end{equation}

where \(F_k(X)\) denotes the \(k\)-th cumulative probability from the ordinal GPS, \(d_1,\ldots,d_K\) denote the ordered treatment levels scaled to the unit interval, with \(0<d_1<d_2<\cdots<d_K=1\), and \(a(X)\) is the fitted scalar parameter controlling the shape of the power curve.

Thus, $a(X)$ provides a scalar summary of the entire
ordinal treatment assignment distribution. Although
the GPS-CDF approach has demonstrated favorable empirical
performance in matching and stratification
\cite{Brown,Greene}, its formal balancing-score
properties have not previously been established.
In this paper, we show that, under the stated assumptions,
$a(X)$ is a strictly monotone transformation of the
scalar propensity-function index $\theta(X)$ and therefore
inherits its balancing property. This establishes a
theoretical foundation for the GPS-CDF construction
in the ordinal treatment setting. We further illustrate
the theoretical results using four observational datasets,
examining the relationship between $a(X)$ and
$\theta(X)$, covariate balance, and exposure--outcome
associations.

\section{Scalar Balancing Score: Methodology and Theoretical Results}
\subsection{Geometric Uniqueness and Monotonicity of the GPS-CDF Projection}
In this section, we provide the mathematical proof for the result claimed above. The argument proceeds in two steps. First, we establish that the fitted GPS-CDF scalar $\hat{t}(\theta)$ is a well-defined,
unique function of the ordinal balancing index $\theta$ --- this requires a geometric
argument based on the tubular geometry of regular power curves embedded in Euclidean
space with $L^2$ norm, since $\hat{t}(\theta)$ arises as a nearest-point projection onto
a curve rather than a closed-form transformation (Part I).

Second, using the stochastic ordering property of the ordinal GPS-CDF, we show that this
projection is order-preserving: larger cumulative GPS-CDF vectors project to smaller
values of $t$ (Part II).\\

For $t=\exp(a)>0$ and $0<d_1<\cdots<d_{K-1}<1$, let

\begin{equation}
\label{eq:gamma}
\gamma(t)=\left(d_1^t,\ldots,d_{K-1}^t\right).
\end{equation}
Here, \(\gamma(t)\) denotes the one-parameter power-family curve used in the GPS-CDF construction in equation~\eqref{eq:power}.
Let
$$
F(\theta)=\left(F_1(\theta),\ldots,F_{K-1}(\theta)\right)
$$
denote the true ordinal GPS-CDF vector indexed by the scalar ordinal balancing index \(\theta\), the population analogue of equation~\eqref{eq:cdf}.
The fitted GPS-CDF scalar is obtained by the nonlinear least-squares projection
\begin{equation}
\label{eq:that}
\widehat t(\theta)
=
\arg\min_{t>0}
Q(t,\theta),
\end{equation}
where
\begin{equation}
\label{eq:Q}
Q(t,\theta)
=
\sum_{k=1}^{K-1}
\left\{d_k^t-F_k(\theta)\right\}^2
=
\left\|F(\theta)-\gamma(t)\right\|^2.
\end{equation}
The fitted scalar on the original GPS-CDF scale is
\begin{equation}
\label{eq:ahat}
\widehat a(\theta)=\log\{\widehat t(\theta)\}.
\end{equation}

\subsubsection*{Part I: Geometric Uniqueness}

\begin{assumption}[Compact interior parameter space]
The relevant portion of the power-family curve is restricted to a compact interval
$
[t_L,t_U]\subset (0,\infty).
$
\end{assumption}

This assumption avoids boundary behavior as \(t\to 0\) or \(t\to\infty\). In practice, it excludes boundary cases in which one or more treatment probabilities are arbitrarily close to 0 or 1.

\begin{lemma}[Regularity of the power-family curve]
The curve $\gamma(t)$
is a smooth regular embedded one-dimensional curve on \([t_L,t_U]\).
\end{lemma}

\noindent\emph{See the proof in the Supplementary Material.}

\begin{assumption}[Tubular-neighborhood condition]
The ordinal GPS-CDF curve \(F(\theta)\) lies in a sufficiently small tubular neighborhood of the compact curve
$$
\Gamma=\{\gamma(t):t\in[t_L,t_U]\}.
$$
That is, there exists \(\varepsilon>0\) such that
$$
\operatorname{dist}\{F(\theta),\Gamma\}<\varepsilon
$$
for every \(\theta\) in the relevant range. In addition, for each such $\theta$, every minimizer of $Q(t,\theta)$ lies in $(t_L,t_U)$.

\end{assumption}

\begin{lemma}[Unique nearest-point projection]
Under the compactness, regularity, and tubular-neighborhood assumptions, each \(F(\theta)\) has a unique nearest-point projection onto \(\Gamma\). Equivalently,
$$
\widehat t(\theta)
=
\arg\min_{t\in[t_L,t_U]}
\left\|F(\theta)-\gamma(t)\right\|^2
$$
exists, is unique, and is an interior point of \([t_L,t_U]\), provided \(F(\theta)\) remains within the tubular neighborhood and the projection does not fall on the boundary.
\end{lemma}

\noindent\emph{Proof in the Supplementary Material.}

\subsubsection*{Part II: Ordering and Monotonicity}

\begin{assumption}[Stochastic ordering of the ordinal GPS-CDF]
For \(\theta_1<\theta_2\),
$$
F_k(\theta_1)>F_k(\theta_2),
\qquad k=1,\ldots,K-1.
$$
\end{assumption}

\begin{lemma}[Order preservation of the least-squares GPS-CDF projection]
Let \(F^H\) and \(F^L\) be two ordinal GPS-CDF vectors satisfying Assumption 3, and
\[
F^H_k\ge F^L_k,
\qquad k=1,\ldots,K-1,
\]
with strict inequality for at least one \(k\). Then, larger cumulative-probability vectors are projected to smaller values of the power-family coordinate \(t\).
\end{lemma}

\noindent\emph{Proof in the Supplementary Material.}

\subsubsection*{Main Result}\hspace{.1cm}
Using Assumptions ~1--3 and the results of Lemmas~1--3, we prove the main results of this paper, stated in Theorem 1.

\begin{theorem}[Geometric Characterization of the GPS-CDF Projection]
Suppose Assumptions ~1--3 hold.
Then the fitted GPS-CDF coordinate
\[
\widehat t(\theta)
=
\arg\min_{t\in[t_L,t_U]}
\left\|F(\theta)-\gamma(t)\right\|^2
\]
is unique and a strictly monotone function of \(\theta\). Consequently,
\[
\widehat a(\theta)=\log\{\widehat t(\theta)\}
\]
is also a strictly monotone function of \(\theta\).
\end{theorem}

\begin{proof}
By the regularity of \(\gamma\) (Lemma 1) and the tubular-neighborhood assumption, the nearest-point projection of \(F(\theta)\) onto \(\Gamma\) (Lemma 2) is unique and interior. Hence \(\widehat t(\theta)\) in equation~\eqref{eq:that} is well-defined.

By Assumption 3, if \(\theta_1<\theta_2\), then
\[
F_k(\theta_1)>F_k(\theta_2)
\]
for every \(k=1,\ldots,K-1\). By the order-preserving projection (Lemma 3) we have
\[
\widehat t(\theta_1)<\widehat t(\theta_2).
\]
Thus \(\widehat t(\theta)\) is strictly increasing in \(\theta\). Since the logarithm in equation~\eqref{eq:ahat} is strictly increasing on \((0,\infty)\),
\[
\widehat a(\theta)=\log\{\widehat t(\theta)\}
\]
is also strictly increasing in \(\theta\).
\end{proof}

\section{GPS-CDF as a Balancing Score}
Because the ordinal treatment assignment mechanism is fully characterized by the scalar
balancing index $\theta(X)$ (equation~\eqref{eq:single_index}), the result of \citet{Imai} gives
$Z \perp X \mid \theta(X)$, as in equation~\eqref{eq:bal_theta}. Theorem 1 establishes that $a(X) = \log\{\hat{t}(\theta(X))\}$
is a strictly monotone, one-to-one transformation of $\theta(X)$. Because $a(X)$ and
$\theta(X)$ generate the same sigma-field --- any event defined in terms of one can be
recovered from the other --- conditioning on $a(X)$ is informationally equivalent to
conditioning on $\theta(X)$. It follows immediately that
\begin{equation}
\label{eq:bal_a}
Z \perp X \mid a(X).
\end{equation}
This equivalence is the central contribution of the paper. It shows that the GPS-CDF scalar $a(X)$, a construction introduced by
\citet{Greene} for its empirical performance in matching and stratification,
is a valid balancing score in the formal sense. This is not merely a convenient
dimension reduction of the full ordinal GPS vector, but is balancing-score-preserving
in the exact formal sense of \citet{Imbens} and \citet{Imai}. This closes a gap between an empirically motivated method and
the theoretical balancing-score framework: $a(X)$ achieves the same confounding-control
guarantee as the full GPS vector $r(X)$ or the latent index $\theta(X)$, while remaining
a scalar. Practically, this means analysts using $a(X)$ for matching or stratification
under the ordinal GPS-CDF construction are not trading theoretical guarantees for
computational convenience. Table~\ref{tab:balancing_scores} summarizes the main balancing-score results that preceded this work.

\begin{table}[!htbp]
\centering
\caption{Evolution of balancing-score representations for binary, multi-valued, and ordinal treatments.}
\label{tab:balancing_scores}
\small
\begin{tabular}{@{}p{0.18\textwidth}p{0.09\textwidth}p{0.29\textwidth}p{0.32\textwidth}@{}}
\toprule
Reference & Year & Representation & Key result \\
\midrule
Rosenbaum \& Rubin & 1983 & Binary scalar propensity score $e(X)$ & Introduced the propensity score as a scalar balancing score for binary treatments. \\
Imbens & 2000 & Full generalized propensity score vector $r(X)$ & Established the GPS vector as a balancing score for multi-valued treatments. \\
Imai \& van Dyk & 2004 & Parametric scalar propensity-function index $\theta(X)$ & Established a scalar balancing score under the propensity-function framework. \\
Brown et al.; Greene et al. & 2020--21 & Scalar representation $a(X)$ of the full GPS vector & Introduced the GPS-CDF scalar representation for multi-valued and ordinal treatments. \\
Present work & 2026 & Scalar GPS-CDF representation $a(X)$ & Established a balancing-score interpretation under the stated single-index and projection assumptions. \\
\bottomrule
\end{tabular}
\end{table}

\section{Illustrative Application to Four Observational Datasets}

\subsection{Data and Study Population}

We considered four observational datasets to illustrate
the proposed methodology across different study populations,
ordinal exposures, and binary outcomes (Table~\ref{tab:datasets}).
Datasets A and B were obtained from the National Health and
Nutrition Examination Survey (NHANES), with mortality outcomes
from the NCHS linked mortality files

\noindent \cite{NHANES,NHANESMortality}. Dataset C was derived from the
NHANES I Epidemiologic Follow-up Study (NHEFS)
\cite{NHEFS}, and Dataset D from a radical prostatectomy
cohort \citep{Cata2011}. Because our
aim is to illustrate the balancing properties of the GPS-CDF scalar within the
analytic samples, not to estimate population-level quantities, we deliberately conducted
unweighted analyses that do not use the survey weights, strata or primary
sampling units. Accordingly, odds ratios and confidence intervals are conditional, model-based estimates for these analytic samples and are not nationally representative estimates.

\begin{table}[ht]
\centering
\caption{Summary of the four observational datasets.}
\label{tab:datasets}
\small
\setlength{\tabcolsep}{3pt}
\renewcommand{\arraystretch}{1.25}
\begin{tabular}{@{}
l
>{\raggedright\arraybackslash}p{0.23\textwidth}
>{\centering\arraybackslash}p{0.11\textwidth}
r
>{\raggedright\arraybackslash}p{0.22\textwidth}
>{\raggedright\arraybackslash}p{0.18\textwidth}
@{}}
\toprule
Data & Study population & Yr & $N$ &
Ordinal exposure & Outcome \\
\midrule

A & NHANES; daily smokers aged 40--79
& 1999--2010 & 3,185
& Cigarettes/day: 1--10, 11--20,
21--30, $>30$
& Nine-year all-cause mortality \\

B & NHANES; adults aged 40--79
& 2011--2014 & 6,295
& Physical activity: inactive,
low, moderate, high
& Mortality through 2019 \\

C & NHEFS; smokers attending
1982 follow-up
& 1971--1982 & 1,629
& Cigarettes/day: 1--10, 11--20,
21--30, $>30$
& Mortality, 1983--1992 \\

D & Transfused radical
prostatectomy patients
& 1998--2007 & 288
& Red-cell storage age:
younger, middle, older
& Biochemical recurrence \\
\bottomrule
\end{tabular}
\end{table}

Datasets A and C examine smoking intensity and mortality
in two distinct populations, providing related applications
with the same four-level ordinal exposure. Dataset B
considers physical activity and mortality, extending the
evaluation to a different exposure and covariate structure.
Dataset D examines red-cell storage age and biochemical
recurrence in a smaller clinical cohort with three exposure
levels. Collectively, these datasets allow us to examine
the empirical performance of the proposed method across
different sample sizes, exposure distributions, and
observational settings.

\subsection{Data and Analytical Approach}
The objective is to illustrate the practical implications of the theoretical balancing result established in Sections~2--3. We first estimate the generalized propensity score vector $\widehat{r}(X)$ defined in equation~\eqref{eq:gps} and construct the corresponding scalar GPS-CDF score $\widehat{a}(X)$ using the projection procedure in equations~\eqref{eq:that}--\eqref{eq:ahat}. We then examine the extent to which conditioning on this scalar score balances the observed covariates across ordinal exposure levels. Covariate balance is evaluated before and after adjustment using average and maximum absolute standardized mean difference (SMD), with particular attention to whether the scalar representation adequately captures the multivariate treatment assignment mechanism. This analysis provides an empirical illustration of the balancing properties of the GPS-CDF construction, complementing the theoretical results.

One-to-one optimal non-bipartite matching was performed
using the \texttt{nbpMatching} R package, with distance
$(|a_i-a_j|+10^{-6})^2/(Z_i-Z_j)^2$. Matched pairs with the same exposure level ($Z_i=Z_j$) were dropped before analysis.
For the trimmed analysis, matched pairs with scalar
score differences exceeding 0.2 standard deviations
were discarded without re-matching. The NHANES Dataset B was matched within sex-by-survey-cycle blocks.

Stratification was performed by dividing subjects into
quintiles of the estimated scalar score $a(X)$.
Exposure--outcome associations were estimated using
logistic regression with stratum indicators.
The same procedure was applied to the proportional-odds
linear predictor $\theta(X)$ for comparison.

For matched analyses, exposure--outcome associations were estimated with conditional logistic regression stratified on matched pair, with exposure entered as a
numeric level, so that the odds ratio is per one-level increase in exposure. 

\subsection{Empirical Evaluation of Theoretical Properties}

We evaluated the empirical properties of the scalar GPS-CDF
across the four datasets (Table~\ref{tab:empirical}) with the GPS vector estimated by proportional-odds (PO) models, generalized boosted models (GBM)
\citep{McCaffrey2013,Greene}, and multinomial logistic regression, which ignores the
ordering of the exposure. Unless otherwise stated, ``GPS-CDF'' results in the
figures use $\widehat a(X)$ computed from the GBM-estimated GPS, and ``PO'' results use the
proportional-odds linear predictor $\theta(X)$. The scalar score
was perfectly rank-correlated with the linear predictor
in all datasets (Spearman's $\rho=1$), consistent with
the theoretical monotonicity result. The Brant test
indicated modest departures from proportional odds in
Datasets A and C, a more substantial departure in
Dataset B, and no detectable departure in Dataset D, providing a range of scenarios in which to compare parametric and nonparametric approaches.
After conditioning on the PO-derived scalar score,
residual covariate--exposure association was not
significant in Dataset A ($p=0.199$) or D ($p=0.682$),
but remained significant in B ($p=0.005$) and C
($p=0.025$). Bootstrap $p$-values use 200 replicates, so the smallest attainable value is
$1/201\approx0.005$. Flexible GPS estimation improved these
diagnostics in Dataset C but not B, illustrating the
importance of the underlying assignment structure.

\begin{table}[!htbp]
\centering
\caption{Empirical evaluation of the scalar GPS-CDF
across four observational datasets.}
\label{tab:empirical}
\small
\begin{tabular}{lcccc}
\toprule
 & A & B & C & D \\
\midrule
Brant test $\chi^2/\mathrm{df}$
  & 1.41 & 2.12 & 1.42 & 1.00 \\
Brant test $p$-value
  & 0.038 & $<0.001$ & 0.042 & 0.447 \\
Spearman $\rho$: $a(X)$ vs.\ $\theta(X)$
  & 1.000 & 1.000 & 1.000 & 1.000 \\
\addlinespace[3pt]
\multicolumn{5}{l}{Residual covariate--exposure
association: bootstrap $p$-values} \\
PO linear predictor $\theta(X)$
  & 0.124 & 0.005 & 0.020 & 0.816 \\
PO-derived $a(X)$
  & 0.199 & 0.005 & 0.025 & 0.682 \\
GBM-derived $a(X)$
  & 0.975 & 0.010 & 0.995 & 0.721 \\
Multinomial-derived $a(X)$
  & 1.000 & 0.030 & 0.781 & 0.985 \\
\bottomrule
\end{tabular}

\medskip
\parbox{\linewidth}{%
\footnotesize
\textit{Note:} A = NHANES smoking intensity;
B = NHANES physical activity;
C = NHEFS smoking intensity;
D = red-cell storage age.
PO = proportional odds; GBM = gradient boosting
machine. Residual association tests assess whether
baseline covariates remain associated with exposure
after conditioning on the indicated score.
Reported $p$-values are calibrated using a
parametric bootstrap with 200 replicates; the smallest attainable value is $1/201\approx0.005$. Multinomial-derived: GPS vector estimated by multinomial
logistic regression. 
}
\end{table}

\subsection{Covariate Balance}
\begin{figure}[!htbp]
\centering
\includegraphics[width=0.95\linewidth]{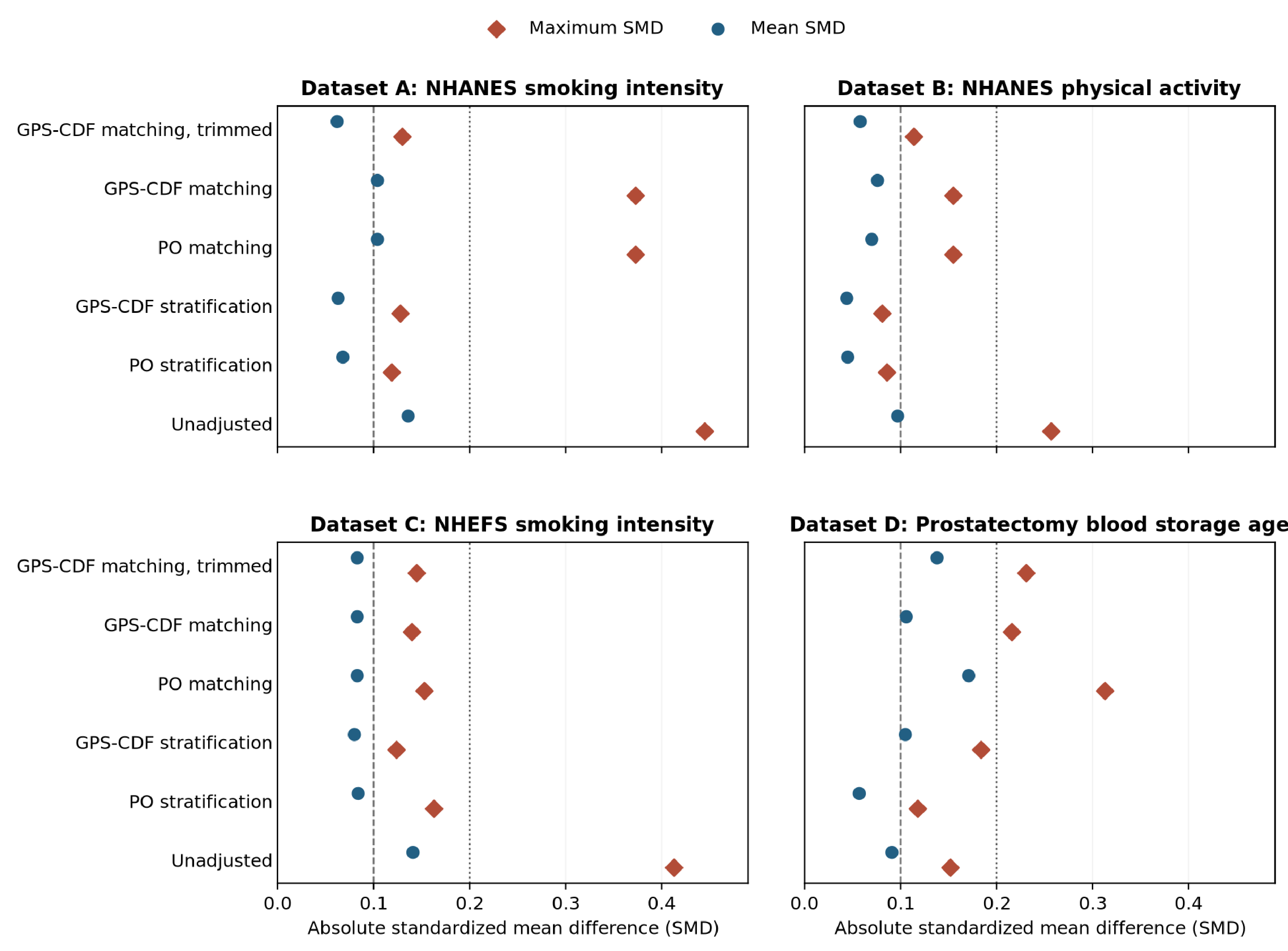}
\caption{Covariate balance before and after adjustment
across four observational datasets. Circles represent
mean absolute standardized mean differences (SMDs),
and diamonds represent maximum absolute SMDs.
Vertical reference lines indicate SMD thresholds
of 0.10 (dashed) and 0.20 (dotted).
PO = proportional odds; GPS-CDF = generalized
propensity score cumulative distribution function scalar $\widehat a(X)$, computed from the
GBM-estimated GPS.}
\end{figure}
Covariate balance was evaluated using standardized mean
differences (SMDs) across exposure groups
(Figure 1). Before adjustment, mean SMDs
ranged from 0.091 to 0.141 across datasets, with maximum
SMDs ranging from 0.152 to 0.445. Stratification generally
provided the best balance, reducing mean SMDs to
0.044--0.105 with the GPS-CDF and 0.045--0.084 with
the PO linear predictor. Maximum SMDs were also
generally reduced, with no covariates exceeding
0.2 after stratification by either score. GPS-CDF
stratification achieved slightly lower mean SMDs than
PO stratification in Datasets A--C, whereas PO
stratification had the lower mean SMD in Dataset D (which had no proportional odds violation). Matching was less effective overall, although
GPS-CDF matching improved balance relative to
PO matching in Dataset D. Trimming further improved
matching balance in Dataset A but produced mixed
results in the remaining datasets.

Although stratification reduced covariate imbalance
substantially, maximum SMDs remained above 0.10
in three of the four datasets under both methods,
while all remained below 0.20.

\subsection{Exposure--Outcome Associations}
\begin{figure}[ht]
\centering
\includegraphics[width=0.95\linewidth]{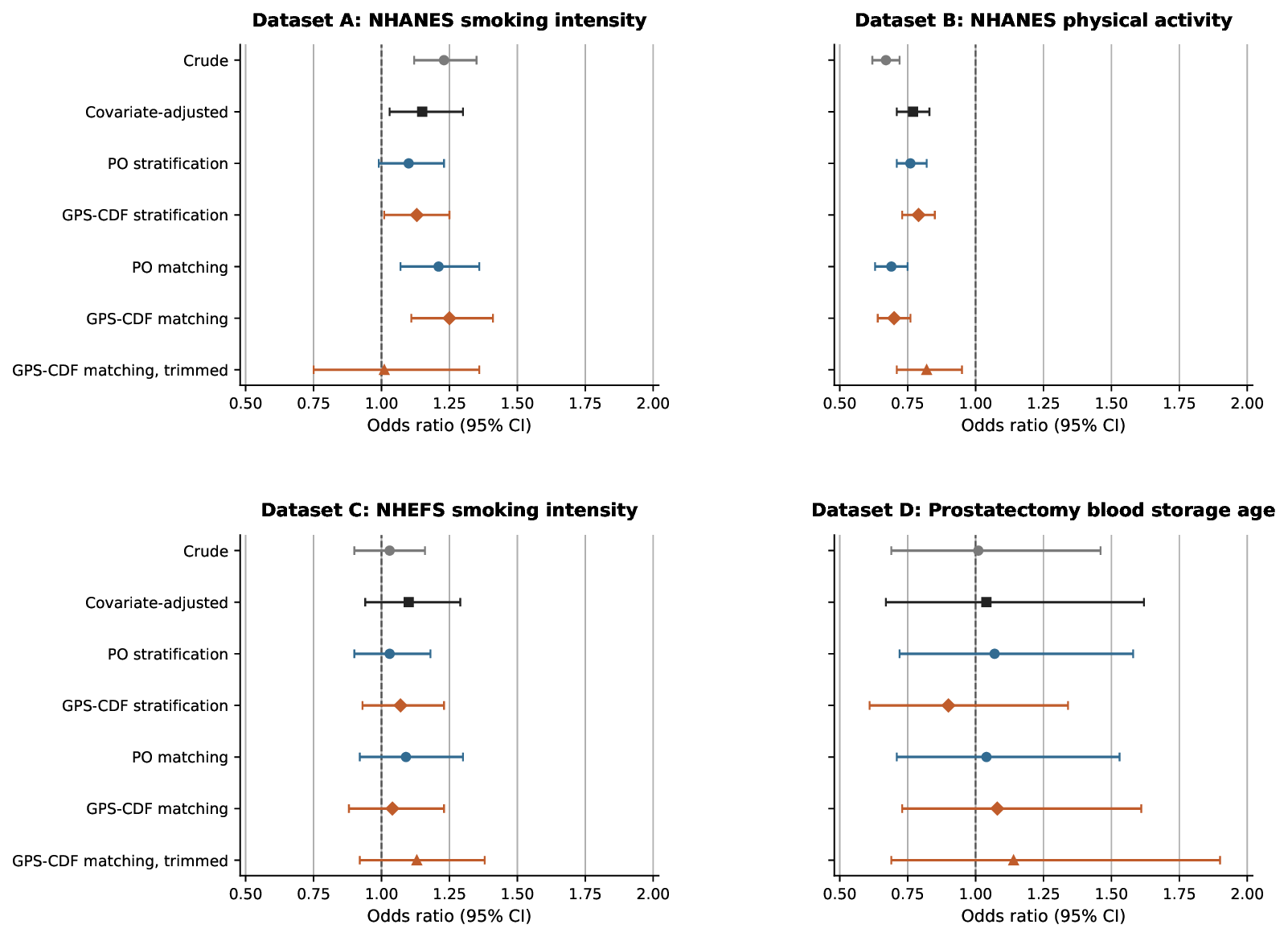}
\caption{Exposure--outcome associations across four
observational datasets. Points represent odds ratios
per one-level increase in exposure, with horizontal
lines indicating 95\% confidence intervals.
The dashed vertical line denotes the null value
(OR = 1). Gray circles: crude; black squares: covariate-adjusted;
blue circles: PO score; orange diamonds: GPS-CDF score;
orange triangles: GPS-CDF matching, trimmed.
PO = proportional odds; GPS-CDF = generalized
propensity score cumulative distribution function scalar $\widehat a(X)$, computed from the
GBM-estimated GPS.}
\label{fig:outcome}
\end{figure}

Exposure--outcome associations were estimated as odds
ratios (ORs) per one-level increase in exposure
(Figure~\ref{fig:outcome}). We present exposure--outcome associations to illustrate
the GPS-CDF approach rather than compare estimator
performance, which cannot be determined from
observational effect estimates alone.

In Dataset A, GPS-CDF
stratification yielded an OR of 1.13 (95\% CI:
1.01--1.25), comparable to covariate-adjusted
regression (OR = 1.15, 95\% CI: 1.03--1.30).
GPS-CDF matching produced a larger estimate
(OR = 1.25), whereas trimming reduced the estimate
to 1.01. In Dataset B, GPS-CDF stratification
(OR = 0.79) closely agreed with covariate-adjusted
regression (OR = 0.77), although residual
covariate--exposure association remained.
Estimates in Datasets C and D were generally close
to the null across methods. Overall, GPS-CDF
stratification produced estimates comparable to
conventional covariate adjustment and PO
stratification, whereas matching and trimming
yielded more variable results.

\newpage

\section{Discussion}

We establish a formal connection between the GPS-CDF scalar of \citet{Greene} and balancing score theory; the GPS-CDF scalar $a(X)$ satisfies $Z \perp X \mid a(X)$ (equation~\eqref{eq:bal_a}), and is
therefore a valid balancing score in the ordinal treatment setting. This follows because $a(X)$ is a strictly monotone, one-to-one
transformation of the scalar balancing index $\theta(X)$ of \citet{Imai}, and therefore
inherits its balancing property: conditioning on $a(X)$ is informationally equivalent
to conditioning on $\theta(X)$.

Unlike many ordinal propensity score implementations that operate on a single
propensity score coordinate corresponding to the observed treatment level, the
GPS-CDF construction utilizes the entire generalized propensity score vector
through a scalar representation. The present result provides a theoretical
justification for this construction and helps explain its favorable empirical
performance observed by \citet{Brown} and \citet{Greene}.

Our empirical findings further illustrate the role of
the treatment assignment structure in determining the
balancing performance of the GPS-CDF scalar. In Dataset A,
where the single-index assumption was approximately
satisfied, conditioning on the scalar removed detectable
residual covariate--exposure association. In contrast,
Dataset B exhibited substantial departures from this
structure, and residual association persisted even with
flexible GPS estimation. Dataset C showed modest
departures from proportional odds, although flexible
GPS estimation improved balance, while Dataset D had
little measured confounding to remove. Across datasets,
stratification generally achieved better covariate
balance than matching, with performance comparable to
stratification on the proportional odds linear predictor, as consistent with prior findings \cite{Brown,Greene}.
Although maximum SMDs remained above 0.10 in several
analyses, similar residual imbalance under both
approaches suggests that characteristics of the
observed data, potentially including limited overlap,
may constrain achievable balance, underscoring that
not all observational datasets are equally suitable
for causal inference \cite{Austin2009,Stuart2010,McCaffrey2013}. Exposure--outcome
estimates were generally consistent with conventional
covariate adjustment, but agreement in effect estimates
does not itself establish adequate balance or estimator
superiority. Taken together, these findings support
the theoretical results while emphasizing the importance
of the underlying assignment structure and empirical
balance diagnostics.

Covariate balance is a central criterion for evaluating
propensity score methods \cite{Stuart2010,Austin2009},
motivating approaches such as the covariate balancing
propensity score (CBPS) of \citet{ImaiRatkovic2014}.
Recent work has further emphasized that flexible
propensity score estimation does not necessarily ensure
covariate balance \cite{Shang2025}, and that performance
varies across treatment settings and estimands
\cite{Austin2026}. Residual imbalance may also reflect
limited covariate overlap \cite{Barnard2026}, while
recent extensions to survey and attrition weighting
highlight the importance of sampling structure and
target population \cite{McCaffrey2024}.
In contrast to methods that explicitly optimize empirical
balance, the present work establishes a theoretical
balancing property of a scalar representation of the
full generalized propensity score vector. Our empirical
findings underscore the distinction between this
theoretical property and balance achieved in practice.

To our knowledge, this is the first result establishing that a nonparametric scalar
representation of the full generalized propensity score vector is a balancing score.
Existing scalar balancing scores in the multi-valued and ordinal treatment settings,
including the propensity-function index of \citet{Imai}, are derived from parametric
assignment models, most commonly generalized linear or generalized linear mixed models.
The GPS-CDF scalar $a(X)$, by contrast, requires no such parametric assignment model:
it is constructed directly from the fitted generalized propensity score vector itself. More fundamentally, the present work broadens the class of admissible scalar balancing representations by establishing that a nonparametric scalar representation constructed from the full generalized propensity score vector also satisfies the balancing-score property. This has broad implications for applications and future
theoretical derivations, since scalar balancing scores can now be constructed and
justified without committing to a parametric treatment assignment mechanism.
Whether analogous results hold in the multinomial setting of \citet{Brown} remains an
open question. The multinomial construction of \citet{Brown} selects, among candidate
orderings of the treatment levels, the cumulative GPS arrangement that best
balances the observed covariates, in the spirit of the covariate balancing
propensity score of \citet{ImaiRatkovic2014}. The argument developed here may
extend to that setting, which we leave for future work.

\section*{Declarations}

\noindent\textbf{Conflict of Interest}

\noindent The authors declare no conflicts of interest.

\medskip
\noindent\textbf{Use of Artificial Intelligence}

\noindent Generative artificial intelligence was used to assist with
language editing and manuscript organization. All mathematical
arguments, analyses, and conclusions were developed by the
authors, with selected derivations and arguments checked using
artificial intelligence. The authors independently reviewed
all results and arguments and take full responsibility for
the manuscript.

\section*{Data and Code Availability}

The datasets analyzed in this study are publicly available
from the repositories cited in the manuscript, except for
the radical prostatectomy dataset, which is subject to the
data-sharing conditions of the original study. R code
supporting the analyses will be made available to reviewers
during peer review and deposited in a public repository
prior to publication.

\section*{Supplementary Material: Mathematical Proofs} 
This section provides mathematical proofs for Lemma 1-3.

\begin{proof} {\bf LEMMA 1.} \\
For each coordinate, $\gamma_k(t)=d_k^t$.
Thus
$$
\gamma_k'(t)=d_k^t\log(d_k).
$$
Since \(0<d_k<1\), we have \(\log(d_k)<0\), and since \(d_k^t>0\), it follows that
$\gamma_k'(t)\neq 0$ for every \(k\). Hence
$\gamma'(t)\neq 0$
for all \(t\in[t_L,t_U]\). Therefore, \(\gamma\) is a smooth regular curve.

Moreover, because each coordinate \(d_k^t\) is strictly decreasing in \(t\), the map \(t\mapsto \gamma(t)\) is injective (one-to-one). Thus \(\gamma\) is an embedded one-dimensional curve on the compact interval.
\end{proof}

\begin{proof} {\bf LEMMA 2}.\\
By the tubular-neighborhood theorem for smooth embedded submanifolds\cite{Hirsch}, every compact smooth embedded submanifold of Euclidean space admits a neighborhood on which the nearest-point projection is well-defined and unique. By Lemma 1, \(\Gamma\) is a compact regular embedded one-dimensional curve in \(\mathbb{R}^{K-1}\), hence, there exists a sufficiently small tubular neighborhood of \(\Gamma\) such that each point in that neighborhood has a unique nearest point on \(\Gamma\).

Because \(F(\theta)\) is assumed to lie in this neighborhood, the minimizer
$$
\widehat t(\theta)
=
\arg\min_{t\in[t_L,t_U]}
\left\|F(\theta)-\gamma(t)\right\|^2
$$
exists and is unique. If the nearest point does not occur at \(t_L\) or \(t_U\), then the minimizer is interior.
\end{proof}

\begin{proof} {\bf LEMMA 3}.\\
By Assumption 2, both vectors lie in the tubular neighborhood of \(\Gamma\), and Lemma 2 imply that  their nearest-point projections are unique and interior. Let
$$
t_H=\pi(F^H),
\qquad
t_L=\pi(F^L).
$$
Then, we show
$$
t_H<t_L.
$$
We first show that \(t_H>t_L\) is impossible.
Suppose, for contradiction, that
\[
t_H>t_L.
\]
By optimality of \(t_H\) for \(F^H\),
\[
Q(t_H,F^H)\le Q(t_L,F^H).
\]
By optimality of \(t_L\) for \(F^L\),
\[
Q(t_L,F^L)\le Q(t_H,F^L).
\]
Adding the two inequalities gives
\[
Q(t_H,F^H)-Q(t_L,F^H)
+
Q(t_L,F^L)-Q(t_H,F^L)
\le 0.
\]

Now write
\[
\gamma_H=\gamma(t_H),
\qquad
\gamma_L=\gamma(t_L).
\]
Then
\[
Q(t_H,F^H)-Q(t_L,F^H)
=
\|\gamma_H-F^H\|^2-\|\gamma_L-F^H\|^2.
\]
Expanding the two squared norms,
\[
\begin{aligned}
\|\gamma_H-F^H\|^2-\|\gamma_L-F^H\|^2
&=
\left(\|\gamma_H\|^2-2(F^H)^\top\gamma_H+\|F^H\|^2\right)\\
&\quad-
\left(\|\gamma_L\|^2-2(F^H)^\top\gamma_L+\|F^H\|^2\right)\\
&=
\|\gamma_H\|^2-\|\gamma_L\|^2
-2(F^H)^\top(\gamma_H-\gamma_L).
\end{aligned}
\]
Similarly,
\[
\begin{aligned}
Q(t_L,F^L)-Q(t_H,F^L)
&=
\|\gamma_L-F^L\|^2-\|\gamma_H-F^L\|^2\\
&=
\|\gamma_L\|^2-\|\gamma_H\|^2
-2(F^L)^\top(\gamma_L-\gamma_H).
\end{aligned}
\]
Adding these two identities cancels the squared-norm terms:
\[
\begin{aligned}
&Q(t_H,F^H)-Q(t_L,F^H)
+
Q(t_L,F^L)-Q(t_H,F^L)\\
&\qquad=
-2(F^H)^\top(\gamma_H-\gamma_L)
-2(F^L)^\top(\gamma_L-\gamma_H)\\
&\qquad=
2(F^L-F^H)^\top(\gamma_H-\gamma_L).
\end{aligned}
\]

Because \(F^H_k\ge F^L_k\), we have
\[
F^L-F^H\le 0
\]
component-wise, with strict inequality in at least one component. Also, since \(t_H>t_L\) and every coordinate of \(\gamma(t)\) is strictly decreasing in \(t\),
\[
\gamma_H-\gamma_L<0
\]
componentwise. Therefore,
\[
(F^L-F^H)^\top(\gamma_H-\gamma_L)>0.
\]
Hence
\[
Q(t_H,F^H)-Q(t_L,F^H)
+
Q(t_L,F^L)-Q(t_H,F^L)
>0,
\]
which contradicts the inequality obtained from optimality. Therefore,
\[
t_H>t_L
\]
is impossible, and so
\[
t_H\le t_L.
\]

It remains to rule out equality. Suppose
\[
t_H=t_L=t_*.
\]
Because the projections are interior, the first-order conditions hold:
\[
\{\gamma(t_*)-F^H\}^\top \gamma'(t_*)=0,
\]
and
\[
\{\gamma(t_*)-F^L\}^\top \gamma'(t_*)=0.
\]
Subtracting the first equation from the second gives
\[
(F^H-F^L)^\top \gamma'(t_*)=0.
\]
However,
\[
F^H-F^L\ge 0
\]
componentwise, with strict inequality in at least one component, while
\[
\gamma'_k(t_*)=d_k^{t_*}\log(d_k)<0
\]
for every \(k\). Therefore,
\[
(F^H-F^L)^\top \gamma'(t_*)<0,
\]
which is impossible. Thus equality cannot occur, and hence
\[
t_H<t_L.
\]
\end{proof}

\bibliographystyle{apalike}
\bibliography{staciabib}

\end{document}